\documentclass[a4paper,11pt]{article}
\usepackage{pos}
\usepackage{multirow}

\title{Effect of different formalisms in neutrino decoherence}

\author*[a]{Monojit Ghosh}
\author[b]{Rudra Majhi}
\author[c]{Koushik Pal}
\author[c]{Rukmani Mohanta}

\affiliation[a]{Center of Excellence for Advanced Materials and Sensing Devices, Ru{\dj}er Bo\v{s}kovi\'c Institute, 10000 Zagreb, Croatia}

\affiliation[b]{Nabarangpur College, Nabarangpur - 764059, Odisha, India}

\affiliation[c]{School of Physics,  University of Hyderabad, Hyderabad - 500046,  India}

\emailAdd{mghosh@irb.hr}

\abstract{In this proceedings, we discuss two formalisms of quantum decoherence in neutrino oscillation within the open quantum system approach. In Formalism-A, the decoherence matrix is taken to be diagonal in the matter mass eigenstate basis, whereas in Formalism-B, it is diagonal in the vacuum mass eigenstate basis and is rotated to the matter mass basis via a unitary transformation. We compare the two formalisms in the context of the future long-baseline experiments DUNE and P2SO. We find that the two formalisms give identical probabilities in vacuum when the decoherence parameter $\Gamma$ is small, but they differ significantly in presence of matter. As a consequence, the bounds on $\Gamma$ as well as the sensitivities to mass ordering, octant of $\theta_{23}$ and CP violation depend on the choice of the formalism.}

\FullConference{13th Neutrino Oscillation Workshop (NOW 2026)\\
31 August - 6 September 2026\\
Otranto, Italy\\}

\begin{document}
\maketitle

\section{Decoherence in neutrino oscillation}

Neutrino oscillation is a quantum mechanical interference phenomenon arising from the coherent superposition of neutrino mass eigenstates. If this coherence is lost during propagation, the interference pattern gets damped, which is known as decoherence. There are two types of decoherence. Kinematic decoherence appears in the wave packet formalism, where the wave packets of different mass states separate due to their different velocities. Dynamic decoherence appears when the neutrino is treated as an open quantum system interacting with an environment, for example space-time foam originating from quantum gravity. In this work, we adopt the open quantum system formalism. Here the evolution of the density matrix $\rho$ is governed by the Lindblad master equation
\begin{equation}
\frac{d\rho}{dt} = -i\left[\mathcal{H},\rho\right] + \mathcal{D}[\rho], \qquad \mathcal{D}[\rho] = \mathcal{D}_{jk}\,\rho_k\,\lambda_j ,
\end{equation}
where $\mathcal{H}$ is the Hamiltonian for neutrino oscillation in matter, $\mathcal{D}$ is the dissipator and $\lambda_j$ are the Gell-Mann matrices. The oscillation probability is obtained as $P_{\alpha\beta}={\rm Tr}[\rho_\alpha(0)\,\rho_\beta(L)]$, with $L$ being the baseline.

\section{Formalism-A and Formalism-B}

In Formalism-A~\cite{BalieiroGomes:2018gtd}, the decoherence matrix is defined to be diagonal and energy independent in the matter mass eigenstate basis, i.e., the basis which diagonalizes the Hamiltonian in matter with constant density:
\begin{equation}
\mathcal{D}^{\rm A}_{jk} = -{\rm diag}\left(\Gamma_{21},\Gamma_{21},0,\Gamma_{31},\Gamma_{31},\Gamma_{32},\Gamma_{32},0\right), \qquad \Gamma_{31}=\Gamma_{21}+\Gamma_{32}-2\sqrt{\Gamma_{21}\Gamma_{32}} .
\label{eq:DA}
\end{equation}
In this case, each interference term of the standard probability in matter gets multiplied by a damping factor $e^{-\Gamma_{jk}L}$. As a result, $P_{\mu e}$ mainly depends on $\Gamma_{21}$, whereas $P_{\mu\mu}$ depends on both $\Gamma_{21}$ and $\Gamma_{32}$. This formalism was also used in our earlier study for ESSnuSB~\cite{ESSnuSB:2024yji}.

However, it was argued in Ref.~\cite{Carpio:2017nui} that Formalism-A is valid only in a few cases, and that it produces a purported peak in the appearance channel probability. According to Ref.~\cite{Carpio:2017nui}, the correct way is to define the decoherence matrix in the vacuum mass eigenstate basis and then rotate it to the matter mass basis via a unitary transformation. We call this Formalism-B~\cite{Carpio:2017nui}, where the decoherence matrix in the vacuum basis reads
\begin{equation}
\mathcal{D}^{\rm B}_{jk} = -{\rm diag}\left(\Gamma_{2},\Gamma_{2},0,\Gamma_{4},\Gamma_{4},\Gamma_{4},\Gamma_{4},0\right).
\label{eq:DB}
\end{equation}

In order to compare the two formalisms, we put $\Gamma_{21}=\Gamma_2$ and $\Gamma_{31}=\Gamma_{32}=\Gamma_4$ in Eq.~(\ref{eq:DA}). This gives $\Gamma_2=4\Gamma_4$, and after redefining $\Gamma_2\equiv\Gamma$, we obtain a single decoherence matrix $\mathcal{D}_{jk} = -{\rm diag}(\Gamma,\Gamma,0,\Gamma/4,\Gamma/4,\Gamma/4,\Gamma/4,0)$, for which both formalisms can be applied.

\section{Results for DUNE and P2SO}

We compare the two formalisms in DUNE and P2SO, where the matter effect is substantial. For DUNE, we consider a baseline of 1300~km, a 40~kt LArTPC far detector and a 1.2~MW beam, and use the official GLoBES configuration files with 6.5 years each of neutrino and antineutrino running. For P2SO, we consider a baseline of 2595~km and a 450~kW beam from Protvino to the Super-ORCA detector with 3 years each of neutrino and antineutrino running. The simulations are performed with GLoBES~\cite{Huber:2004ka}, and the oscillation parameters are taken from NuFIT~6.1 assuming normal ordering. For details, see Ref.~\cite{Majhi:2026qla}.

\begin{figure}[t]
\centering
\includegraphics[width=0.56\linewidth]{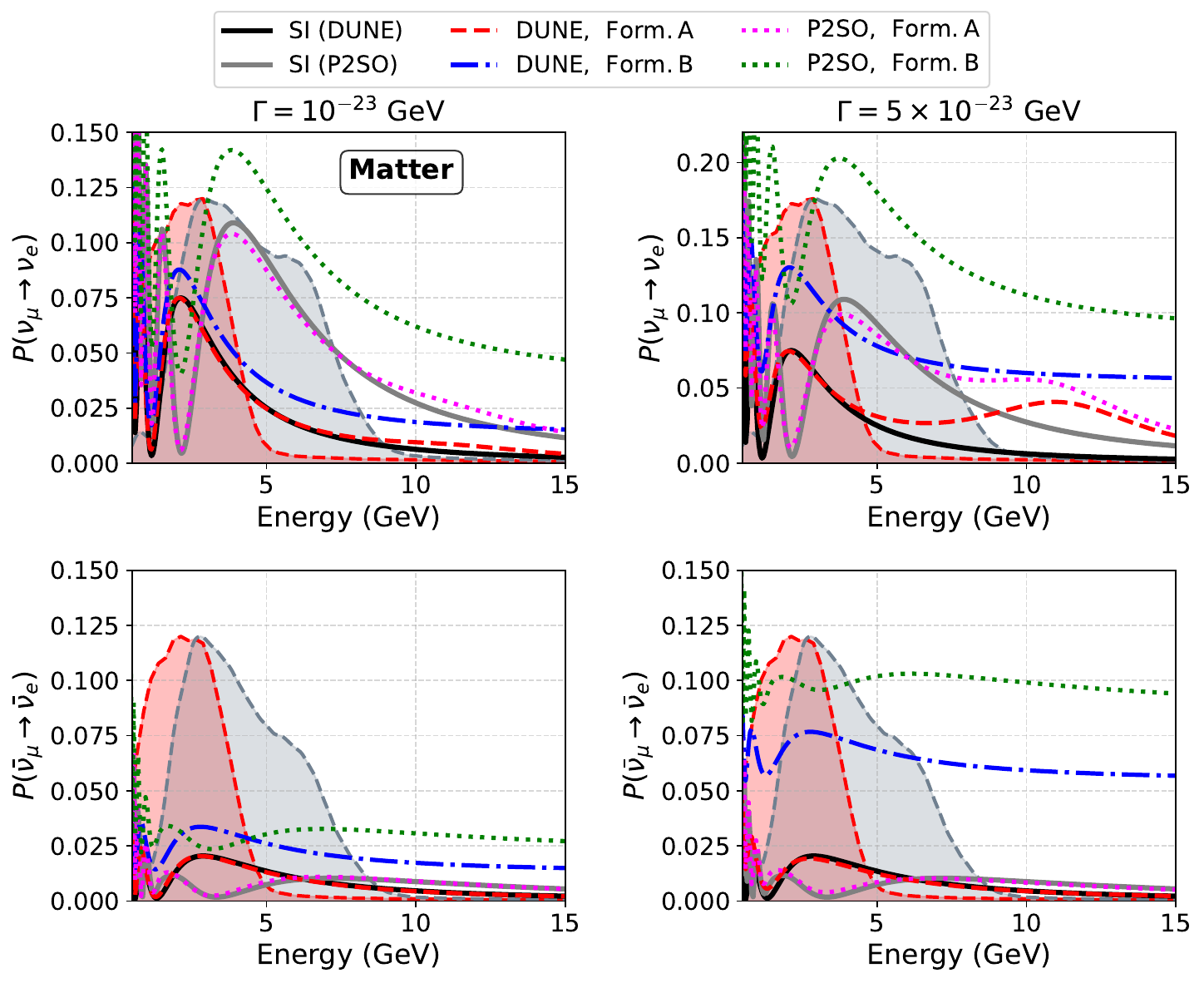}
\caption{Appearance probabilities in matter for DUNE and P2SO, for neutrinos (upper row) and antineutrinos (lower row), with $\Gamma=10^{-23}$~GeV (left) and $5\times10^{-23}$~GeV (right). Solid curves are for the standard case and dashed curves are for Formalism-A and B. The shaded regions show the fluxes.}
\label{fig:prob}
\end{figure}

\textbf{Probability:} We have checked that in vacuum, the probabilities of the two formalisms are exactly the same for small $\Gamma$ (e.g., $10^{-23}$~GeV), but they tend to differ when $\Gamma$ is large. In matter (Fig.~\ref{fig:prob}), the two formalisms differ significantly even for $\Gamma=10^{-23}$~GeV. Formalism-A almost coincides with the standard case, whereas Formalism-B enhances the probability. For $\Gamma=5\times10^{-23}$~GeV, the difference increases further and the purported peak around 11~GeV becomes visible in Formalism-A.

\textbf{Bounds:} In vacuum, the bounds from Formalism-A and Formalism-B are very close for DUNE and slightly different for P2SO. In presence of matter, the difference gets significantly enhanced, and Formalism-B provides better bounds for both experiments. Here we would like to emphasize that the purported peak in Formalism-A appears for $\Gamma$ much larger than these bounds and hence does not affect them.

\begin{figure}[t]
\centering
\includegraphics[width=0.29\linewidth]{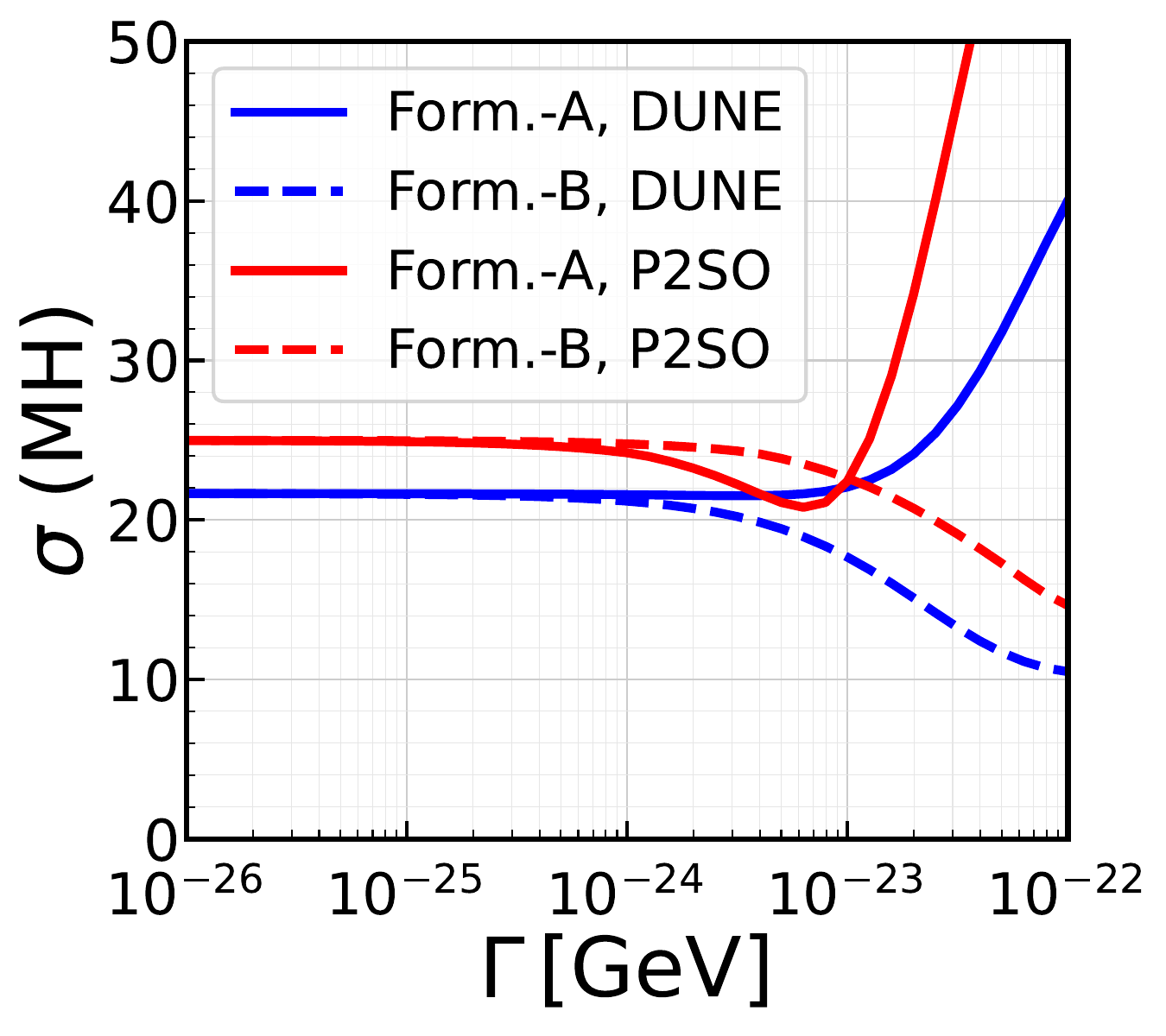}
\includegraphics[width=0.29\linewidth]{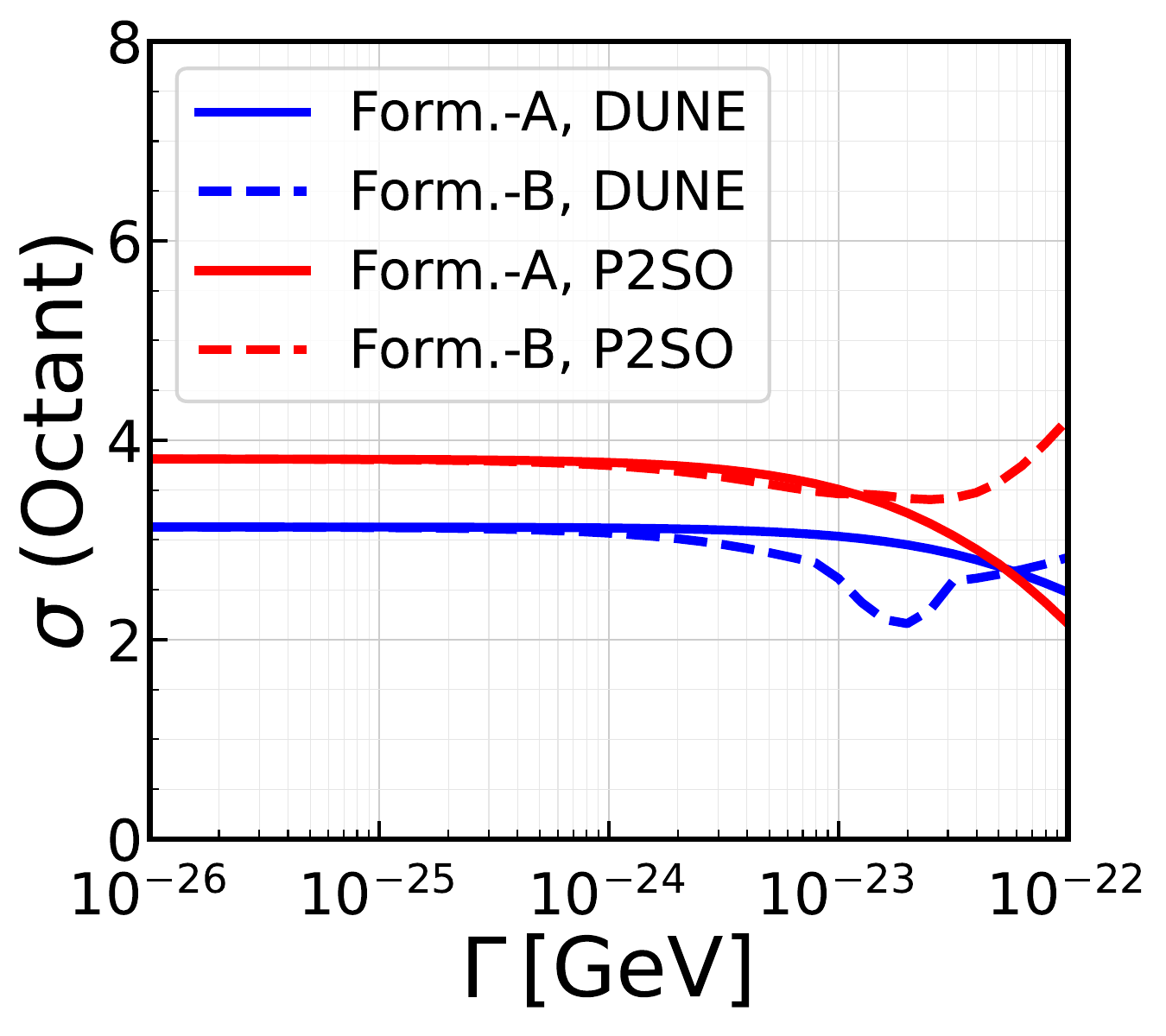}
\includegraphics[width=0.29\linewidth]{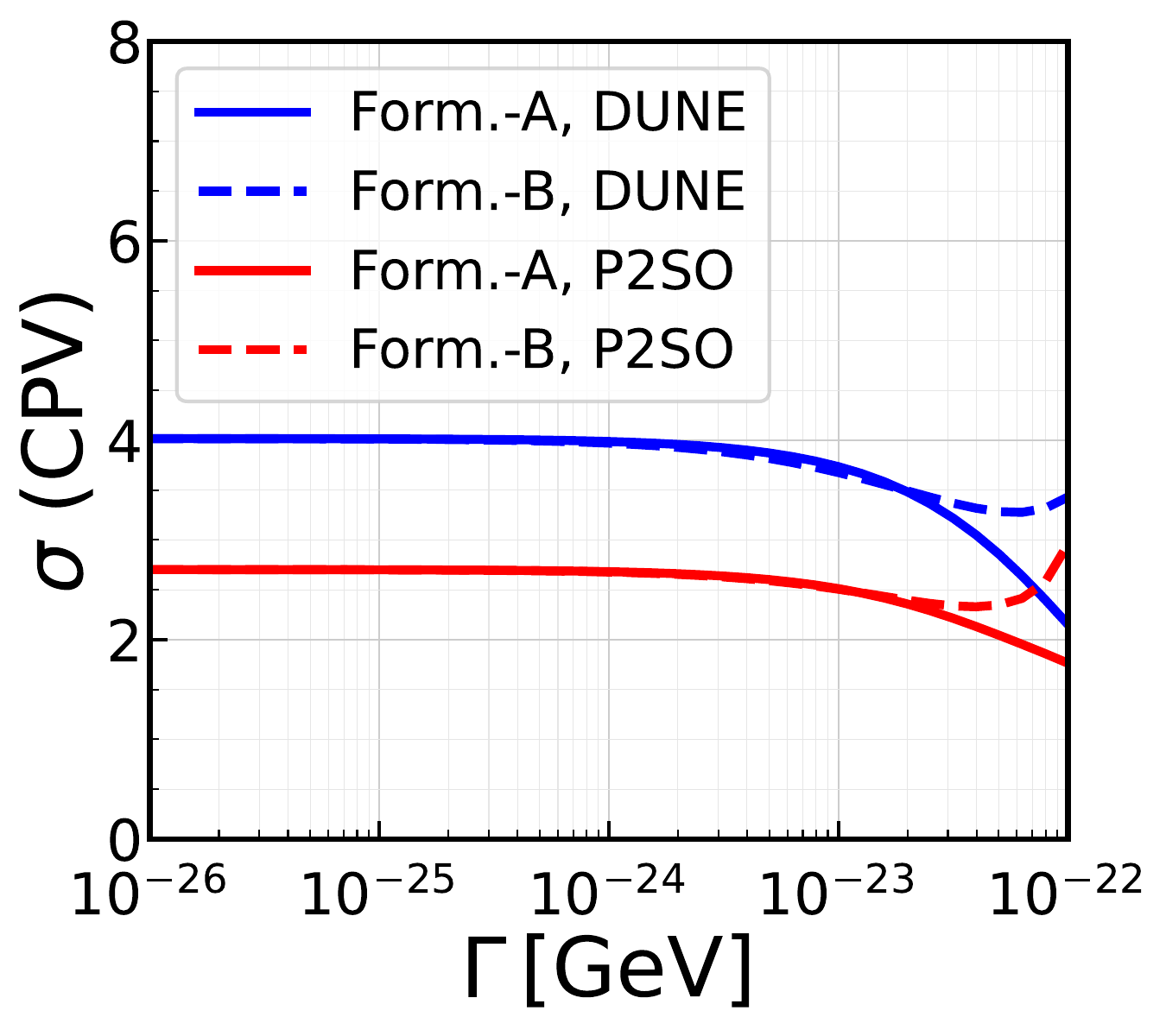}
\caption{Mass ordering (left), octant (middle) and CPV (right) sensitivities as a function of $\Gamma$ in Formalism-A (solid) and Formalism-B (dashed). Blue (red) curves are for DUNE (P2SO).}
\label{fig:sens}
\end{figure}

\textbf{Sensitivity:} In Fig.~\ref{fig:sens}, we show the sensitivities to mass ordering, octant of $\theta_{23}$ and CP violation as a function of $\Gamma$. For $\Gamma\lesssim10^{-24}$~GeV, both formalisms give the same sensitivities, close to the standard case, while for larger $\Gamma$ they start to differ. For mass ordering, Formalism-A gives better sensitivity than Formalism-B. For octant, Formalism-B shows a bump, i.e., the sensitivity first decreases and then increases with $\Gamma$, due to degeneracy. For CP violation, Formalism-B gives better sensitivity. In all cases, the difference between the two formalisms is more pronounced for P2SO than for DUNE.

\section{Summary}

The two decoherence formalisms are the same in vacuum when the decoherence is small, but in matter they differ, leading to significantly different sensitivities in experiments with large matter effect. Hence one should be careful in choosing the formalism while fitting actual data. As Formalism-B takes into account the matter effect properly, we believe that it is more accurate. This work represents the views of the authors and not of the DUNE Collaboration.

\acknowledgments
The work of the speaker has been in part funded by the Ministry of Science and Education of the Republic of Croatia grant No.~PK.1.1.10.0002, within the framework of the second Swiss Contribution under grant MAPS IZ11Z0$\_$230193 by the Swiss National Science Foundation and the Croatian Science Foundation, and by the European Union under the NextGenerationEU Programme. Views and opinions expressed are however those of the author(s) only and do not necessarily reflect those of the European Union. Neither the European Union nor the granting authority can be held responsible for them.

\end{document}